\documentclass[3p,times,authoryear]{elsarticle}
\usepackage{amsmath,amssymb,amsfonts,amsthm,bm}
\usepackage{graphicx,booktabs,array,tabularx}
\usepackage{microtype}
\usepackage[hidelinks]{hyperref}
\biboptions{authoryear,round,semicolon}
\newtheorem{theorem}{Theorem}
\newtheorem{lemma}{Lemma}
\newtheorem{corollary}{Corollary}
\newcommand{\PoA}{\operatorname{PoA}}
\newcommand{\NE}{\operatorname{NE}}
\newcommand{\Cmax}{C_{\max}}

\newcommand{\svec}{\boldsymbol{s}}
\newcommand{\pos}[1]{\left[#1\right]_+}
\newcommand{\ind}{\mathbf{1}}
\graphicspath{{figures/}}
\hypersetup{pdfauthor={Long Zhang, Zhiwen Wang, Wei Sheng}}
\journal{Computers \& Operations Research}
\begin{document}
\begin{frontmatter}
\title{The price of anarchy in scheduling games under mixed SPT--LPT coordination mechanisms: Exact and speed-dependent bounds}
\author[label1,label2]{Long Zhang\corref{cor1}}
\cortext[cor1]{Corresponding author.}
\ead{zhanglong@qfnu.edu.cn}
\address[label1]{School of Management, Qufu Normal University, Rizhao 276826, China}
\address[label2]{Institute of Operations Research, Qufu Normal University, Rizhao 276826, China}
\begin{abstract}
In distributed scheduling systems, selfish jobs select machines to minimize their individual completion times, whereas a system designer specifies local sequencing policies to promote overall efficiency. We investigate the pure price of anarchy (PoA) under a mixed coordination mechanism combining shortest processing time (SPT) and longest processing time (LPT) policies. For identical parallel machines, we establish the exact PoA of the total completion time as $m/h$, where $m$ is the number of machines and $h$ is the number of SPT machines. For two uniform machines, we characterize the exact makespan PoA as a piecewise function of their speed ratio and show that its maximum is $\sqrt{2}$. For general uniform machines, we derive makespan bounds based on critical-job deviations and speed-dependent capacity constraints. For the total completion time, we establish a general lower bound $S/S_H$, prove its tightness when $S>(2h-1)s_m$, and develop a finite linear programming upper bound valid for arbitrarily many jobs. Here, $S$ and $S_H$ denote the total speeds of all machines and of the SPT machines, respectively, and $s_m$ is the largest speed. Experiments on 36,000 strictly heterogeneous speed vectors yield mean relative gaps of 9.67\% and 1.94\% for the makespan and total completion time, respectively. The results provide instance-independent guarantees with respect to job counts while retaining the heterogeneity of machine speeds.
\end{abstract}
\end{frontmatter}

\section{Introduction}\label{sec:intro}
The increasing autonomy of production departments, order agents, and manufacturing resources has made decentralized scheduling an important issue in distributed manufacturing. Rather than relying exclusively on a central planner, individual decision makers may independently select processing resources according to their own completion-time objectives. Such decisions are influenced by the sequencing policies announced by the machines. Although these policies can be used to coordinate decentralized behavior, an equilibrium schedule need not achieve the system-wide optimum. Understanding the worst efficiency loss induced by local sequencing policies is therefore fundamental to the design of distributed scheduling systems.

Two classical sequencing policies illustrate the trade-off faced by a system designer. The shortest processing time (SPT) policy prioritizes short jobs and is optimal for minimizing the total completion time on a single machine. The longest processing time (LPT) policy prioritizes long jobs and is a natural component of load-balancing procedures. When the two policies coexist in the same system, jobs can choose not only machines with different processing capabilities but also different priority structures. This interaction complicates the analysis of equilibrium efficiency. In particular, a long job on a fast LPT machine may discourage shorter jobs from using that machine even when a centralized schedule could allocate them to it efficiently.

\citet{lee2011} introduced hybrid local policies in scheduling games on identical parallel machines. They established the exact price of anarchy (PoA) for the makespan and a lower bound for the total completion time, together with a matching upper bound when there is only one SPT machine. More recently, \citet{zhang2025} investigated SPT--LPT mixed coordination mechanisms in distributed manufacturing, including equilibrium construction and PoA bounds on identical and uniform machines. Nevertheless, a tight characterization of the total completion time for an arbitrary number of SPT machines on identical machines remains desirable. For uniform machines, the previously reported upper bounds depend on the number of jobs or on the ratio between the largest and smallest speeds and do not fully exploit the joint structure of speed heterogeneity and local sequencing rules.

We revisit these questions using the same mixed coordination framework. Our analysis concerns all pure Nash equilibria, rather than only those generated by a particular equilibrium construction algorithm. On uniform machines, we fix the complete speed vector and seek guarantees that hold for every finite job instance. This distinction is particularly important for the total completion time because its PoA can be unbounded if the speed vector is allowed to vary without restriction.

The main contributions are as follows.
\begin{itemize}
\item For identical parallel machines, we establish the exact PoA of the total completion time, $m/h$, for every $1\le h<m$. A componentwise dominance property for the SPT subsystem yields an upper bound that matches the asymptotic construction of \citet{lee2011}.
\item For two uniform machines, with one SPT machine no faster than the LPT machine, we derive the exact makespan PoA for every speed ratio. Its maximum over all admissible speed ratios is $\sqrt{2}$, attained when the ratio itself equals $\sqrt{2}$.
\item For general uniform machines with distinct speeds, we derive a speed-dependent makespan upper bound from the capacity available to jobs preceding a critical job under the LPT policy. A constructive lower bound based on small jobs and blocking jobs complements the upper bound. Both bounds can be computed without specifying the number or processing requirements of the jobs.
\item For general uniform machines, we establish the lower bound $S/S_H$ for the total completion time and prove that it is tight under the sufficient condition $S>(2h-1)s_m$. We also introduce a finite linear programming upper bound based on rank-dependent combinations of equilibrium inequalities, and establish its validity for arbitrary job counts. A computational study involving 36,000 speed vectors assesses the resulting theoretical intervals for both objectives.
\end{itemize}

The remainder of the paper is organized as follows. Section~\ref{sec:literature} reviews the related literature. Section~\ref{sec:model} describes the model and preliminary results. Sections~\ref{sec:identical} and~\ref{sec:two} establish the exact PoA results for identical and two uniform machines, respectively. Sections~\ref{sec:makespan} and~\ref{sec:total} develop the bounds for general uniform machines. Section~\ref{sec:experiments} reports the computational results, and Section~\ref{sec:conclusion} concludes the paper.

\section{Related literature}\label{sec:literature}
The PoA quantifies the worst loss of system efficiency arising from equilibrium behavior, relative to a centralized optimum \citep{koutsoupias1999}. In decentralized scheduling, local sequencing policies serve as coordination mechanisms by specifying how a machine processes the jobs that select it. \citet{immorlica2009} studied the efficiency and equilibrium properties of such mechanisms across different machine environments. Their framework provides a natural representation of noncooperative machine selection, in which jobs are players and completion times determine individual costs.

\citet{lee2011} extended this framework to hybrid policies in which $h$ of $m$ identical machines use SPT and the remaining $m-h$ machines use LPT. For the makespan objective, they established the exact PoA $2-\min\{1/h,2/(m+1)\}$. For the total completion time, they derived the lower bound $m/h$ and proved tightness for $h=1$. Their critical-job inequalities and worst-case constructions motivate the analysis developed in Sections~\ref{sec:two} and~\ref{sec:makespan}.

\citet{zhang2025} subsequently studied mixed coordination mechanisms for identical and uniform equipment in distributed manufacturing. For uniform machines, they proposed an equilibrium construction algorithm under a nondecreasing ordering of machine speeds. Their reported PoA upper bounds are $1+(1-1/m)s_m/s_1$ for the makespan and $ns_m/s_1$ for the total completion time, where $n$ denotes the number of jobs. Our objective is to obtain bounds that use the entire speed vector and are independent of $n$. In addition, our upper-bound proofs use necessary equilibrium inequalities that hold for every pure equilibrium of the specified game.

The efficiency of the pure SPT policy on uniform (also called related) machines is itself a nontrivial problem. \citet{hoeksma2019} bounded the total-completion-time PoA between $e/(e-1)$ and 2. \citet{berger2025} improved the general upper bound to $2-1/(4m-2)$, obtaining $3/2$ for two machines and $2-1/(2m)$ for divisible speeds. The latter property means that each machine speed is an integer multiple of every smaller speed. These results concern exclusively SPT machines; they cannot be applied directly to mixed SPT--LPT systems. In our setting, both the ordering of jobs and the concentration of processing capacity affect deviations. We exploit the position-coefficient representation of the centralized total completion time and introduce rank-dependent weights on the equilibrium inequalities for both groups of machines.

\section{Problem description and preliminaries}\label{sec:model}
\subsection{Scheduling game}
Let $J=\{1,\ldots,n\}$ be the set of jobs and $M=\{M_1,\ldots,M_m\}$ the set of machines. Job $j$ has a processing requirement $p_j>0$, and machine $M_i$ has a speed $s_i>0$; hence the processing time of job $j$ on $M_i$ is $p_j/s_i$. Without loss of generality, jobs are indexed such that $p_1\le\cdots\le p_n$. All jobs are available at time zero, preemption is not allowed, and each machine processes at most one job at a time. Machines process assigned jobs consecutively without inserted idle time.

Let $H=\{1,\ldots,h\}$ and $L=\{h+1,\ldots,m\}$, where $1\le h<m$. Machines in $H$ follow SPT, whereas machines in $L$ follow LPT. Throughout the paper, equal processing requirements are resolved by a common tie-breaking rule: the job with the smaller index has priority on every machine. This convention is consistent with \citet{lee2011}. On identical machines ($P_m$), $s_i=1$ for all $i$. On uniform machines ($Q_m$), we assume $0<s_1\le\cdots\le s_m$, so that no SPT machine is faster than an LPT machine. The makespan lower-bound construction for general uniform machines and the computational study use strictly increasing speeds. Let
\begin{equation*}
S=\sum_{i=1}^m s_i,\qquad S_H=\sum_{i\in H}s_i,\qquad S_L=S-S_H.
\end{equation*}

Each job is a selfish player whose strategy is to select one machine. A strategy profile is denoted by $\sigma=(\sigma_1,\ldots,\sigma_n)$, where $\sigma_j=i$ if job $j$ selects $M_i$. For a machine under consideration, write $k\prec j$ if job $k$ has priority over job $j$ according to that machine's local policy, including the common tie-breaking rule. The machine is implicit in this notation: the relation is not a single global ordering shared by SPT and LPT machines. For $i=\sigma_j$, the completion time is
\begin{equation}\label{eq:completion}
C_j(\sigma)=\frac{1}{s_i}\left(p_j+\sum_{\substack{k:\sigma_k=i\\ k\prec j}}p_k\right).
\end{equation}
The utility of job $j$ is $ut_j(\sigma)=-C_j(\sigma)$. A profile $\sigma$ is a pure Nash equilibrium (NE) if no job can decrease its completion time by unilaterally changing machines. Equivalently, for each $j\in J$ and each candidate machine $M_i$,
\begin{equation}\label{eq:ne}
s_i C_j(\sigma)\le p_j+\sum_{\substack{k:\sigma_k=i\\ k\prec j}}p_k,
\end{equation}
where $\prec$ is evaluated under the policy of $M_i$. Equality holds when $i=\sigma_j$.

We consider two social objectives, the makespan $\Cmax(\sigma)=\max_{j\in J}C_j(\sigma)$ and the total completion time $F(\sigma)=\sum_{j\in J}C_j(\sigma)$. For a given instance $I$, let $\sigma^*$ denote a centralized optimal schedule for the objective under consideration. Both its machine allocation and its sequencing decisions are unrestricted by the mixed local policies. For fixed $\svec$ and $h$, define
\begin{equation}\label{eq:poa}
\PoA_Z(\svec,h)=\sup_I\;\sup_{\sigma\in\NE(I)}\frac{Z(\sigma)}{Z(\sigma^*)},\qquad Z\in\{\Cmax,F\}.
\end{equation}
The outer supremum ranges over all finite nonempty job sets with positive processing requirements; machines may be empty. A further supremum over speed ratios is considered explicitly for the two-machine makespan result. Table~\ref{tab:notation} summarizes the principal notation.

\begin{table}[!htbp]
\centering\caption{Principal notation.}\label{tab:notation}
\begin{tabularx}{\linewidth}{@{}lX@{}}\toprule
Notation & Definition\\\midrule
$n,m,h$ & Numbers of jobs, machines, and SPT machines, respectively\\
$p_j,s_i$ & Processing requirement of job $j$ and speed of machine $M_i$\\
$H,L$ & Index sets of SPT and LPT machines\\
$S,S_H,S_L$ & Total speeds of all machines, SPT machines, and LPT machines\\
$\sigma,\sigma^*$ & A strategy profile (an NE when specified) and a centralized optimum\\
$P$ & Total processing requirement of all jobs\\
$d_r,D_q$ & The $r$th smallest position coefficient and the sum of the first $q$ coefficients\\
$L_F,U_T$ & Constructive lower and threshold-based upper bounds for the makespan PoA\\
$U_{\mathrm{dual}}$ & Rank-weighted linear programming upper bound for the total-completion-time PoA\\
\bottomrule\end{tabularx}
\end{table}

\subsection{Existence of a pure equilibrium}
For completeness, we describe the two-ended selection procedure associated with the ordered-speed model of \citet{zhang2025}, with explicit treatment of ties. Let $W_i$ be the total processing requirement already assigned to machine $M_i$. At each iteration, select the shortest remaining job $a$ and the longest remaining job $b$, resolving ties by the smaller job index in both selections. If an LPT machine minimizes $(W_i+p_b)/s_i$ over all machines, assign $b$ to such a machine. Otherwise, assign $a$ to an SPT machine minimizing $(W_i+p_a)/s_i$ among the SPT machines. Repeat until all jobs are assigned.

To see why the procedure constructs an equilibrium, suppose that an SPT machine $M_k$ minimizes the predicted completion time of the longest remaining job. For each LPT machine $M_i$, the difference
\[
\frac{W_k+p}{s_k}-\frac{W_i+p}{s_i}
\]
is nondecreasing in $p$, since $s_k\le s_i$. Consequently, if $M_k$ is no worse than an LPT machine for $p_b$, it is also no worse for $p_a\le p_b$. Thus the chosen job always attains a minimum predicted completion time over all machines. Within each group, the order of assignment respects the corresponding sequencing policy, including ties. Previously assigned jobs precede the selected job on each candidate machine. Subsequent assignments do not alter the selected job's completion time on its own machine, and cannot decrease its deviation completion time on another machine. Therefore, all inequalities in \eqref{eq:ne} hold at termination. This existence argument is not required to restrict the equilibria considered in the subsequent upper-bound proofs.

\subsection{Optimal position coefficients}
\begin{lemma}[Optimal position coefficients]\label{lem:slots}
Let $d_1\le d_2\le\cdots$ be the nondecreasing enumeration, with multiplicity, of
\[
\left\{\frac{k}{s_i}:i=1,\ldots,m,\ k=1,2,\ldots\right\},
\]
and let $D_q=\sum_{r=1}^q d_r$. Then the centralized optimal total completion time satisfies
\begin{equation}\label{eq:opt-slots}
F(\sigma^*)=\sum_{r=1}^n d_r p_{n-r+1}.
\end{equation}
\end{lemma}
\begin{proof}
For any fixed allocation, SPT minimizes the total completion time on each machine. If machine $M_i$ processes $k_i$ jobs, the position coefficients, indexed backward from its last processing position, are $1/s_i,2/s_i,\ldots,k_i/s_i$. Thus the objective is a sum of products of processing requirements and position coefficients. For a given set of coefficients, the rearrangement inequality pairs the largest processing requirements with the smallest coefficients. Selecting the $n$ smallest coefficients from the full multiset is at least as good as any other choice. On each machine, the selected coefficients form a prefix, and this assignment is implementable by SPT sequencing. Hence the lower bound is achievable and \eqref{eq:opt-slots} follows.
\end{proof}
Define $p_0=0$ and $\Delta_j=p_j-p_{j-1}\ge0$. Changing the order of summation in \eqref{eq:opt-slots} gives the equivalent representation
\begin{equation}\label{eq:opt-increments}
F(\sigma^*)=\sum_{j=1}^n\Delta_j D_{n-j+1}.
\end{equation}

\section{Identical parallel machines: Exact PoA for the total completion time}\label{sec:identical}
We first derive a dominance property of the SPT subsystem and then use a comparison of centralized optima on different numbers of identical machines to establish the exact PoA.

\subsection{Dominance of the SPT subsystem}
Let $A$ be the set of jobs assigned to SPT machines in an arbitrary NE $\sigma$. For each $i\in H$, define the preceding workload of job $j$ as
\[
W_i(j)=\sum_{\substack{k\in A,\ k<j\\\sigma_k=i}}p_k.
\]
By \eqref{eq:ne}, because all machines have unit speed,
\begin{equation}\label{eq:prefix-ne}
C_j(\sigma)\le p_j+\min_{i\in H}W_i(j).
\end{equation}
For $j\in A$, equality holds: its assigned machine necessarily has a minimum preceding workload among the SPT machines. Thus the SPT part of $\sigma$ can be reproduced by list scheduling the jobs in $A$ in global SPT order, assigning each job to a least-loaded SPT machine.

For a sorted vector $x=(x_1,\ldots,x_h)$ with $x_1\le\cdots\le x_h$, define
\[
\mathcal T_p(x)=\operatorname{sort}(x_1+p,x_2,\ldots,x_h),\qquad p\ge0.
\]
\begin{lemma}[Componentwise dominance]\label{lem:dominance}
If $x\le y$ componentwise, then $\mathcal T_p(x)\le\mathcal T_p(y)$ componentwise. Furthermore, $\mathcal T_p(x)\ge x$ componentwise.
\end{lemma}
\begin{proof}
Increasing the first component of each vector by the same nonnegative quantity preserves componentwise dominance before sorting. Sorting preserves the ordering of the corresponding order statistics. For the second claim, increasing one component cannot reduce any order statistic.
\end{proof}
Let $x(j)$ denote the sorted workload vector of the jobs in $A\cap\{1,\ldots,j-1\}$ on the SPT machines in $\sigma$. Let $y(j)$ denote the sorted workload vector obtained by list scheduling all jobs $1,\ldots,j-1$ on $h$ identical SPT machines. Both vectors are initially zero. If $j\in A$, both vectors undergo $\mathcal T_{p_j}$; otherwise, only $y(j)$ undergoes that transformation. Induction using Lemma~\ref{lem:dominance} gives $x(j)\le y(j)$ componentwise for every $j$. Denoting by $\widehat C_j$ the completion time of job $j$ in the full list schedule, we obtain
\begin{equation}\label{eq:jobdom}
C_j(\sigma)\le p_j+x_1(j)\le p_j+y_1(j)=\widehat C_j.
\end{equation}

Let $F_r(J)$ be the optimal total completion time of $J$ on $r$ identical machines. SPT list scheduling attains this optimum. Indeed, the range of the workloads after each assignment is at most the processing requirement of the most recently assigned job. Because the requirements are nondecreasing, adding the next job to the least-loaded machine makes that machine one of the most loaded. Hence the sorted workload update is a cyclic shift with the new workload at the end, yielding the recurrence $\widehat C_j=p_j+\widehat C_{j-r}$, with $\widehat C_t=0$ for $t\le0$. Summing these completion times and applying Lemma~\ref{lem:slots} gives
\begin{equation}\label{eq:ident-opt}
F_r(J)=\sum_{j=1}^n\left\lceil\frac{n-j+1}{r}\right\rceil p_j.
\end{equation}
By \eqref{eq:jobdom}, $F(\sigma)\le F_h(J)$, whereas $F(\sigma^*)=F_m(J)$.

\subsection{Comparison of optimal position coefficients}
\begin{lemma}\label{lem:G}
For any positive integer $q$ and $1\le h\le m$, define $G_r(q)=\sum_{t=1}^q\lceil t/r\rceil$. Then $hG_h(q)\le mG_m(q)$.
\end{lemma}
\begin{proof}
Write $q=ar+b$, where $a=\lfloor q/r\rfloor$ and $0\le b<r$. Direct summation yields
\begin{equation}\label{eq:G-form}
rG_r(q)=r(a+1)q-\frac{a(a+1)}{2}r^2.
\end{equation}
Extend the right-hand side to a continuous piecewise function of a real variable $x>0$, with $a=\lfloor q/x\rfloor$. Within each interval on which $a$ is constant, its derivative is $(a+1)(q-ax)\ge0$. The expressions on adjacent intervals coincide at their common boundary. Thus this function is nondecreasing, and the claim follows by taking $x=h$ and $x=m$.
\end{proof}

\begin{theorem}\label{thm:identical}
For the scheduling game $P_m(\mathrm{SPT}(h),\mathrm{LPT})$ with individual completion-time costs and the total completion time as the social objective,
\begin{equation}\label{eq:exact-identical}
\PoA_F=\frac{m}{h}.
\end{equation}
\end{theorem}
\begin{proof}
\emph{Upper bound.} Substituting $p_j=\sum_{k=1}^j\Delta_k$ into \eqref{eq:ident-opt} yields $F_r(J)=\sum_{j=1}^n\Delta_jG_r(n-j+1)$. Since $\Delta_j\ge0$, Lemma~\ref{lem:G} implies
\[
F(\sigma)\le F_h(J)\le\frac{m}{h}F_m(J)=\frac{m}{h}F(\sigma^*).
\]
Consequently, $\PoA_F\le m/h$.

\emph{Lower bound.} We use the asymptotic construction of \citet{lee2011}. For a positive integer $\ell$, consider $mh\ell$ unit jobs and $m-h$ long jobs, each with processing requirement $m\ell$. In the proposed equilibrium, distribute the unit jobs cyclically in increasing index order among the $h$ SPT machines, and place one long job on each LPT machine. Every SPT machine has exactly $m\ell$ unit jobs. No unit job can improve by moving to another SPT machine, and moving to an LPT machine would place it behind a long job. Each long job completes at time $m\ell$ and cannot decrease its completion time by deviating. Hence this schedule is an NE, with
\[
F(\sigma)=\frac{hm\ell(m\ell+1)}{2}+(m-h)m\ell.
\]
A feasible centralized schedule assigns $h\ell$ unit jobs to each of the $m$ machines, followed by at most one long job per machine. Its objective value is
\[
\widehat F=\frac{mh\ell(h\ell+1)}{2}+(m-h)(m+h)\ell.
\]
Since $F(\sigma^*)\le\widehat F$, letting $\ell\to\infty$ gives $\PoA_F\ge\lim_{\ell\to\infty}F(\sigma)/\widehat F=m/h$. The upper and lower bounds coincide.
\end{proof}

Theorem~\ref{thm:identical} completes the earlier lower-bound result of \citet{lee2011} for arbitrary $h$. Its tightness refers to the supremum over all job counts and does not assert that $m/h$ is attainable for every fixed $n$.

\section{Two uniform machines: Exact makespan PoA}\label{sec:two}
Consider one SPT machine and one LPT machine with speeds normalized to $s_1=1$ and $s_2=v\ge1$. Normalize the processing requirements so that the centralized optimal makespan is one. Let $R=\Cmax(\sigma)$ for an arbitrary equilibrium, and let $P_1$ and $P_2$ be the total processing requirements assigned to the two machines in $\sigma$. We have
\[
P_1+P_2\le 1+v,\qquad p_j\le v\quad(j\in J).
\]
The analysis uses the processing requirement of a job attaining the equilibrium makespan.

\begin{lemma}[Critical-job threshold]\label{lem:criticaltwo}
Suppose $R>1$ and $C_t(\sigma)=R$. Then $p_t\le1$.
\end{lemma}
\begin{proof}
Suppose $p=p_t>1$. If job $t$ is assigned to the SPT machine, let $B$ be the set of jobs on the LPT machine that would precede $t$ under its local policy. The equilibrium inequality gives $vR\le p+\sum_{j\in B}p_j$. All jobs in $B\cup\{t\}$ have processing requirements greater than one. As the optimal makespan is one, they can only be processed on the machine of speed $v$. Their total requirement is therefore at most $v$, contradicting $R>1$.

If $t$ is assigned to the LPT machine, it is processed last there. Every job on this machine has a processing requirement at least $p>1$ and can only be assigned to the fast machine in an optimal schedule. Thus $P_2\le v$ and $R=P_2/v\le1$, again a contradiction.
\end{proof}

\subsection{Upper bound}
For $R>1$, let $p=p_t\le1$ by Lemma~\ref{lem:criticaltwo}. If $t$ is assigned to the SPT machine, then $P_1=R$. Its deviation to the LPT machine must encounter a preceding workload of at least $vR-p>0$. Since each preceding job has requirement at least $p$, we obtain
\[
P_2\ge\max\{p,vR-p\}\ge \frac{vR}{2}.
\]
Using $P_1+P_2\le 1+v$ gives $R\le 2(v+1)/(v+2)$. Alternatively, $P_1+P_2\ge (v+1)R-p$ and $p\le1$ imply $R\le(v+2)/(v+1)$.

If $t$ is assigned to the LPT machine, then $P_2=vR$. This machine contains at least two jobs, since every job has requirement at most $v$ and $R>1$. As $t$ is processed last, $p\le vR/2$. By the equilibrium inequality for its deviation to the SPT machine, $P_1\ge R-p$. Hence
\[
1+v\ge P_1+P_2\ge(v+1)R-p.
\]
Applying $p\le vR/2$ and $p\le1$ separately gives the same two upper bounds. Thus, for every equilibrium,
\begin{equation}\label{eq:two-upper}
R\le \min\left\{\frac{2(v+1)}{v+2},\frac{v+2}{v+1}\right\}.
\end{equation}
The two expressions coincide at $v=\sqrt{2}$. The first is smaller for $1\le v\le\sqrt{2}$ and the second is smaller for $v\ge\sqrt{2}$.

\subsection{Matching lower bounds}
\paragraph{\texorpdfstring{Case 1: $1\le v\le\sqrt{2}$.}{Case 1: 1 <= v <= sqrt(2).}}
Let $b=v(v+1)/(v+2)$ and consider four jobs with processing requirements $1-b$, $v-b$, $b$, and $b$. If $1-b=0$, omit the zero-size job. Denote the two jobs of size $b$ by $J_a$ and $J_b$, and give $J_b$ a smaller index than $J_a$. Assign the two short jobs and $J_a$ to the SPT machine and $J_b$ to the LPT machine.

Because $0\le1-b\le v-b\le b$, the short jobs have completion times at most $1+v-2b\le b/v$. Neither benefits from moving to the LPT machine, where it would be processed after $J_b$. Job $J_a$ completes at time $1+v-b=2b/v$; moving to the LPT machine would place it after $J_b$, giving the same completion time. Job $J_b$ currently completes at $b/v$ and would require at least $b\ge b/v$ time on the SPT machine. Thus the schedule is an NE, with makespan $2(v+1)/(v+2)$.

A centralized schedule assigns the jobs of requirements $1-b$ and $b$ to the slow machine, and $v-b$ and the other $b$ to the fast machine. Both machines finish at time one. Since the total requirement is $1+v$, the schedule is optimal. This construction establishes the first matching lower bound.

\paragraph{\texorpdfstring{Case 2: $v\ge\sqrt{2}$.}{Case 2: v >= sqrt(2).}}
Let $a=1/(v+1)$ and $b=v-a\ge1$. Consider three jobs with processing requirements $a$, 1, and $b$. Assign the first two to the SPT machine and the third to the LPT machine; if $b=1$, give the latter job priority over the unit job. The short job would complete at $(a+b)/v=1>a$ if it moved. The unit job currently completes at $1+a$, and its completion time after moving to the LPT machine would be $(1+b)/v=1+a$. The long job completes at $b/v$ and cannot benefit from moving to the slower machine. Therefore the schedule is an NE with makespan $1+a=(v+2)/(v+1)$.

The centralized schedule assigning the unit job to the slow machine and the jobs of requirements $a$ and $b$ to the fast machine has makespan one. Again, the total processing requirement is $1+v$, so the optimum equals one. This establishes the second matching lower bound.

\begin{figure}[!htbp]
\centering\includegraphics[width=.78\linewidth]{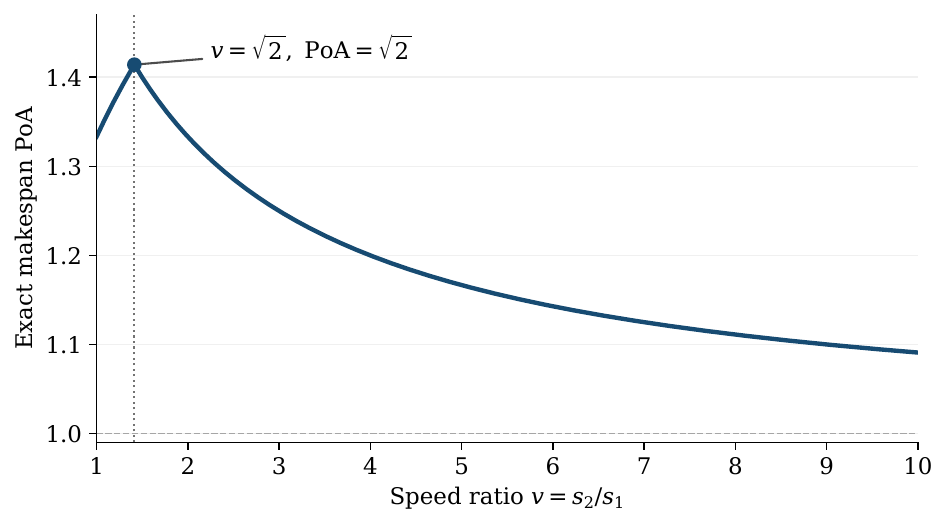}
\caption{Exact makespan PoA as a function of the speed ratio $v=s_2/s_1$.}\label{fig:two}
\end{figure}

\begin{theorem}\label{thm:two}
For two uniform machines, with an SPT machine of speed $s_1$ and an LPT machine of speed $s_2\ge s_1$, let $v=s_2/s_1$. Then
\begin{equation}\label{eq:two-exact}
\PoA_{\Cmax}(v)=
\begin{cases}
\dfrac{2(v+1)}{v+2},&1\le v\le\sqrt{2},\\[5pt]
\dfrac{v+2}{v+1},&v\ge\sqrt{2}.
\end{cases}
\end{equation}
\end{theorem}
\begin{proof}
The constructions in the two cases attain the corresponding terms of the upper bound \eqref{eq:two-upper}.
\end{proof}
\begin{corollary}\label{cor:two}
Over all admissible speed ratios, $\sup_{v\ge1}\PoA_{\Cmax}(v)=\sqrt{2}$, attained at $v=\sqrt{2}$.
\end{corollary}
\begin{proof}
The first branch of \eqref{eq:two-exact} is strictly increasing, and the second is strictly decreasing. Evaluating either branch at $v=\sqrt{2}$ gives $\sqrt{2}$.
\end{proof}
As illustrated in Fig.~\ref{fig:two}, at $v=1$ the PoA equals $4/3$, which is consistent with \citet{lee2011}, and it converges to one as $v\to\infty$. The worst-case efficiency is thus not monotone in speed heterogeneity in this setting.

\section{General uniform machines: Speed-dependent makespan bounds}\label{sec:makespan}
We now consider a fixed speed vector $0<s_1<\cdots<s_m$. Unlike the two-machine setting, a direct characterization of the exact PoA for every speed vector is difficult because jobs preventing a profitable deviation may be distributed across several machines in the centralized optimum. We first exploit necessary capacity conditions for these jobs to obtain an upper bound. We then construct a complementary lower bound by embedding an SPT list schedule into a mixed-policy equilibrium.

\subsection{A threshold-capacity upper bound}
Normalize the optimal makespan to one. For an arbitrary NE with makespan $R$, let $t$ be a critical job satisfying $C_t(\sigma)=R$ and write $p=p_t$. For each machine $M_i$, denote by $A_i$ the total processing requirement of its jobs (excluding $t$) that have priority over $t$ under its local policy. The equilibrium condition \eqref{eq:ne} implies
\begin{equation}\label{eq:critical-prefix}
A_i\ge\pos{s_iR-p},\qquad \pos{x}=\max\{x,0\}.
\end{equation}
If $i\in L$ and $s_iR>p$, the LPT machine must contain at least one job preceding $t$. Such a job has a processing requirement of at least $p$. Consequently, a stronger condition for LPT machines is
\begin{equation}\label{eq:g-def}
A_i\ge g_i(R,p):=
\begin{cases}
0,&s_iR\le p,\\
\max\{p,s_iR-p\},&s_iR>p.
\end{cases}
\end{equation}
The preceding jobs on different machines are disjoint, and they do not include the critical job. As $P=\sum_jp_j\le S$, it follows that
\begin{equation}\label{eq:total-cap}
p+\sum_{i\in H}\pos{s_iR-p}+\sum_{i\in L}g_i(R,p)\le S.
\end{equation}
Furthermore, the critical job and all of its preceding jobs on LPT machines have processing requirements of at least $p$. In a centralized schedule with makespan one, these jobs can only be processed on machines with speeds at least $p$. Defining the available capacity at threshold $p$ by
\[
E(p)=\sum_{i:s_i\ge p}s_i,
\]
we obtain a second necessary condition:
\begin{equation}\label{eq:threshold-cap}
p+\sum_{i\in L}g_i(R,p)\le E(p).
\end{equation}

\begin{theorem}[Threshold-capacity upper bound]\label{thm:UT}
Let $U_T(\svec,h)$ be the supremum of the objective in the following optimization problem:
\begin{equation}\label{eq:UT}
\begin{aligned}
\sup_{R,p}\quad &R\\
\text{s.t.}\quad &p+\sum_{i\in H}\pos{s_iR-p}+\sum_{i\in L}g_i(R,p)\le S,\\
&p+\sum_{i\in L}g_i(R,p)\le E(p),\\
&0\le p\le s_m,\qquad R\ge1.
\end{aligned}
\end{equation}
Then $\PoA_{\Cmax}(\svec,h)\le U_T(\svec,h)$, and
\begin{equation}\label{eq:UT-old}
U_T\le 1+\frac{(m-1)s_m}{S}
\le 1+\left(1-\frac{1}{m}\right)\frac{s_m}{s_1}.
\end{equation}
\end{theorem}
\begin{proof}
For any NE, the normalized makespan and the processing requirement of a critical job satisfy \eqref{eq:total-cap} and \eqref{eq:threshold-cap}, together with $0<p\le s_m$ and $R\ge1$. Hence every equilibrium ratio is bounded above by the supremum in \eqref{eq:UT}. Since $\pos{s_iR-p}\ge s_iR-p$ and $g_i(R,p)\ge s_iR-p$, the total-capacity constraint also implies $SR-(m-1)p\le S$. Using $p\le s_m$ gives the first inequality in \eqref{eq:UT-old}. The second follows from $S\ge ms_1$.
\end{proof}

Problem \eqref{eq:UT} involves only two decision variables. For any fixed $R$, its breakpoints in $p$ are of the form $p=s_i$, $p=s_iR$, and $2p=s_iR$. Within each interval determined by these breakpoints, the two capacity conditions are linear inequalities in $p$. Feasibility can therefore be checked by a finite sequence of interval intersections. Moreover, both left-hand sides are nondecreasing in $R$ for any fixed $p$, permitting a bisection search for the supremum. In the computational implementation, we use closed interval relaxations at the breakpoints and retain the upper end of the final bisection interval. This treatment provides an outer relaxation at the breakpoints and is intended to reduce the risk of underestimation due to numerical rounding.

\subsection{Embedding an SPT schedule in a mixed-policy equilibrium}
To construct difficult instances, we first show how to augment an arbitrary SPT list schedule with one blocking job on each LPT machine.

\begin{lemma}[Equilibrium embedding]\label{lem:embedding}
Let $0<p_1\le\cdots\le p_N=p$ be a sequence of base jobs, assigned in global SPT priority order to the SPT machines by choosing a machine that minimizes the current job's completion time. Denote the resulting completion times by $c_j$ and let $C=c_N$. For every LPT machine $M_i$, add a blocking job of processing requirement
\begin{equation}\label{eq:blocking}
b_i=\max\{p+\varepsilon,s_iC-p\},\qquad \varepsilon>0,
\end{equation}
and assign it to $M_i$. For strictly increasing speeds and sufficiently small $\varepsilon$, the tie-breaking indices of equally sized blocking jobs can be chosen so that the resulting mixed-policy schedule is an NE with makespan $C$.
\end{lemma}
\begin{proof}
Let $W_k(j)$ denote the total processing requirement assigned to SPT machine $M_k$ before base job $j$ is scheduled. By construction,
\[
c_j=\min_{k\in H}\frac{W_k(j)+p_j}{s_k}.
\]
The common SPT ordering ensures that jobs assigned subsequently cannot precede any earlier job. Therefore, no base job has a profitable deviation to another SPT machine. For any LPT machine $M_i$,
\begin{equation*}
c_j-\frac{p_j}{s_i}=\min_{k\in H}\left\{\frac{W_k(j)}{s_k}+p_j\left(\frac{1}{s_k}-\frac{1}{s_i}\right)\right\}.
\end{equation*}
For every $k\in H$, the expression inside the braces is nondecreasing in $j$, because $W_k(j)$ and $p_j$ are nondecreasing and $s_k<s_i$. Its minimum over $k$ is also nondecreasing. Thus $s_ic_j-p_j\le s_iC-p\le b_i$. A base job moving to $M_i$ would follow its blocking job, since $b_i>p\ge p_j$. Its resulting completion time is $(b_i+p_j)/s_i\ge c_j$.

Consider next a blocking job on $M_i$. Since $C\ge p/s_h$ and $s_i>s_h$, we can choose $\varepsilon$ sufficiently small that $p+\varepsilon\le s_iC$. Equation~\eqref{eq:blocking} then gives $b_i/s_i\le C$. If the blocking job moves to an SPT machine, it follows all base jobs on that machine because its processing requirement exceeds $p$. Its new completion time is at least the predicted completion time of the last base job on that SPT machine before the last base job was assigned. By the greedy choice of that job, the latter time is at least $C$. Hence the blocking job cannot improve by moving to any SPT machine.

A move to an LPT machine slower than $M_i$ cannot reduce the blocking job's completion time even if it is processed first. For a faster LPT machine $M_k$, Eq.~\eqref{eq:blocking} gives $b_k\ge b_i$. If the two requirements are equal, give the blocking job on the faster machine the smaller index. Hence the moving job follows the blocking job of $M_k$, and its completion time is
\[
\frac{b_k+b_i}{s_k}\ge\frac{s_kC-p+b_i}{s_k}\ge C\ge\frac{b_i}{s_i}.
\]
All deviations are therefore unprofitable. Finally, the base-job completion times are nondecreasing in their assignment order (all candidate workload-plus-requirement expressions are nondecreasing), and every blocking job completes by time $C$. Thus the mixed equilibrium has makespan $C$.
\end{proof}

\subsection{A constructive lower bound}
The embedding lemma permits a lower-bound construction in which the base jobs consist of many small jobs followed by one critical job. Their total workload can be specified continuously in the limit.

\begin{theorem}[Fluid-construction lower bound]\label{thm:LF}
Let $L_F(\svec,h)$ be the optimal value of the following linear program:
\begin{equation}\label{eq:LF}
\begin{aligned}
\max_{R,p,\{b_i\}}\quad &R\\
\text{s.t.}\quad &S_H\left(R-\frac{p}{s_h}\right)+p+\sum_{i\in L}b_i\le S,\\
&b_i\ge p,\quad b_i\ge s_iR-p,\quad b_i\le s_i, &&i\in L,\\
&0\le p\le s_h,\qquad R\ge1.
\end{aligned}
\end{equation}
Then $L_F(\svec,h)\le\PoA_{\Cmax}(\svec,h)$ for strictly increasing speeds.
\end{theorem}
\begin{proof}
Take any feasible solution of \eqref{eq:LF}. The claim is immediate if $R=1$, so suppose $R>1$. The inequalities $b_i\ge s_iR-p$ and $b_i\le s_i$ imply $p>0$. Define $T=R-p/s_h>0$. Construct a sequence of small jobs, each of processing requirement $\delta$, whose total processing requirement converges to $S_HT$ as $\delta\downarrow0$. Assign them greedily to the SPT machines by earliest completion time. For identical small jobs, this is equivalent to successively selecting the smallest remaining coefficients $k\delta/s_i$ from the SPT machines. The difference between the largest and smallest final workload times is at most $\delta/s_1$. Hence every SPT workload time converges to $T$.

Now append a final base job of processing requirement $p$. Its completion time converges to $\min_{i\in H}(T+p/s_i)=R$. By Lemma~\ref{lem:embedding}, adding one blocking job on each LPT machine produces an NE. As both $\delta$ and $\varepsilon$ approach zero, the blocking-job requirements converge to
\[
b_i^0=\max\{p,s_iR-p\}\le b_i,
\]
and the equilibrium makespan converges to $R$.

To construct a centralized schedule, assign the job of requirement $p$ to $M_h$ and each blocking job to its corresponding LPT machine. Since $p\le s_h$ and $b_i^0\le s_i$, these jobs individually fit in their designated machines' limiting unit-time capacities. The first constraint of \eqref{eq:LF} ensures that the total limiting capacity remaining on the machines is sufficient for the small jobs. More precisely, for any fixed $\eta>0$, sufficiently small $\delta$ and $\varepsilon$ ensure that the designated large jobs fit within a makespan of $1+\eta/2$ and that the total residual capacity at that horizon is at least the total small-job requirement. Greedily filling residual capacities with size-$\delta$ jobs leaves at most $m-1$ such jobs unassigned; they can be accommodated by allowing an additional $m\delta/s_1$ time. Choosing $\delta$ sufficiently small therefore gives a feasible centralized makespan at most $1+\eta$. As $\eta>0$ is arbitrary, the optimal makespan is at most $1+o(1)$.

Taking limits in the ratio of the equilibrium makespan to the centralized feasible makespan yields $\PoA_{\Cmax}\ge R$. Maximizing over the feasible solutions of \eqref{eq:LF} proves the result.
\end{proof}

\begin{corollary}\label{cor:makespan}
For every strictly increasing speed vector and $1\le h<m$,
\begin{equation}\label{eq:makespan-interval}
L_F(\svec,h)\le\PoA_{\Cmax}(\svec,h)\le U_T(\svec,h).
\end{equation}
\end{corollary}

Problem \eqref{eq:LF} is a linear program but can also be evaluated using a simple bisection procedure. For a fixed $R$, feasibility requires $s_m(R-1)\le p\le s_h$, so $R\le1+s_h/s_m$. In this range, choosing $b_i=\max\{p,s_iR-p\}$ is optimal for satisfying the capacity constraint. Thus it suffices to minimize the convex piecewise-linear function
\[
S_H\left(R-\frac{p}{s_h}\right)+p+\sum_{i\in L}\max\{p,s_iR-p\}
\]
over $p\in[s_m(R-1),s_h]$ and check whether its minimum is at most $S$. The minimum can be found by examining the interval endpoints and the breakpoints $p=s_iR/2$ within the interval. For any fixed $p$, increasing $R$ cannot restore infeasibility to feasibility, so bisection is applicable.

The two bounds have complementary sources of slack. The threshold-capacity upper bound uses necessary critical-job inequalities but does not enforce all job deviations or the complete packing of indivisible jobs in the centralized optimum. The lower bound uses a deliberately structured family with one critical job and one blocking job per LPT machine. Accordingly, the interval in \eqref{eq:makespan-interval} need not collapse for general speed vectors. Section~\ref{sec:experiments} examines its width empirically.

\section{General uniform machines: Total-completion-time bounds}\label{sec:total}
We next analyze the total completion time for fixed positive nondecreasing speeds. We first obtain a lower bound based on the combined processing capacity of the SPT group, and then establish a sufficient condition under which this bound is exact. Finally, we develop a rank-weighted linear programming certificate that applies without imposing that condition.

\subsection{A general lower bound}
\begin{theorem}\label{thm:total-lower}
For every nondecreasing positive speed vector and $1\le h<m$,
\begin{equation}\label{eq:sum-lower}
\PoA_F(\svec,h)\ge\frac{S}{S_H}.
\end{equation}
\end{theorem}
\begin{proof}
Consider $N$ jobs of unit processing requirement. Assign them to the SPT machines in common priority order, each time selecting a machine that minimizes the current job's completion time. Let $n_i$ be the number assigned to $M_i$, and let $T=\max_{i\in H}n_i/s_i$. The allocation is equivalent to taking the $N$ smallest position coefficients among the SPT machines. Therefore,
\[
\frac{n_i}{s_i}\le T\le\frac{n_i+1}{s_i},\qquad i\in H.
\]
Summing the corresponding workload inequalities gives $S_HT-h\le N\le S_HT$. Consequently,
\begin{equation}\label{eq:unit-asymptotic}
T=\frac{N}{S_H}+O(1),\qquad n_i=\frac{s_iN}{S_H}+O(1).
\end{equation}
For every LPT machine $M_i$, introduce one long job with processing requirement $b_i=s_iT$ and assign it to $M_i$. All these jobs have requirements greater than one for sufficiently large $N$.

We first verify that this is an NE. Unit jobs cannot improve by moving between SPT machines because of their greedy assignment and the common priority order. Moving to an LPT machine gives completion time $T+1/s_i>T$, so no unit job can improve in that way. Every long job completes at time $T$. Moving to an SPT machine $M_k$ yields a completion time
\[
\frac{n_k+b_i}{s_k}\ge\frac{s_kT-1+b_i}{s_k}\ge T.
\]
Moving to an LPT machine of speed at most $s_i$ cannot help even if the moving job is processed first. A faster LPT machine $M_r$ contains a longer job $b_r>b_i$, so a move there would also yield a completion time exceeding $T$. Thus all unilateral deviations are unprofitable.

By \eqref{eq:unit-asymptotic}, the total completion time of the unit jobs is
\[
\sum_{i\in H}\frac{n_i(n_i+1)}{2s_i}=\frac{N^2}{2S_H}+O(N).
\]
The $m-h$ long jobs each complete at time $T=O(N)$, so
\begin{equation}\label{eq:sum-ne-limit}
F(\sigma)=\frac{N^2}{2S_H}+O(N).
\end{equation}
A feasible centralized schedule distributes the unit jobs over all machines in proportion to their speeds, giving machine $M_i$ a count $s_iN/S+O(1)$, and processes the finitely many long jobs after the unit jobs. Its total completion time is $\widehat F=N^2/(2S)+O(N)$. Since $F(\sigma^*)\le\widehat F$, we obtain
\[
\PoA_F\ge\lim_{N\to\infty}\frac{N^2/(2S_H)+O(N)}{N^2/(2S)+O(N)}=\frac{S}{S_H}.
\]
\end{proof}

The construction generalizes the identical-machine lower bound of \citet{lee2011}. It also clarifies why the fixed-speed formulation is essential: if SPT speeds remain fixed while the LPT speeds increase without bound, $S/S_H$ and hence the PoA become unbounded.

\subsection{An exact PoA under a sufficient speed condition}
\begin{lemma}[SPT deviation bound]\label{lem:SPT-bound}
For any NE, let $\Delta_j=p_j-p_{j-1}$ with $p_0=0$ and $q_j=n-j+1$. Then
\begin{equation}\label{eq:sum-SPT}
F(\sigma)\le\frac{1}{S_H}\sum_{j=1}^n\Delta_j\frac{q_j(q_j+2h-1)}{2}.
\end{equation}
\end{lemma}
\begin{proof}
Applying \eqref{eq:ne} to an arbitrary SPT machine gives
\[
s_iC_j(\sigma)\le p_j+\sum_{\substack{k<j\\\sigma_k=i}}p_k,\qquad i\in H.
\]
Sum over the SPT machines and use the fact that a job can be assigned to only one machine. We obtain $S_HC_j(\sigma)\le hp_j+\sum_{k<j}p_k$. Summing over all jobs yields
\[
S_HF(\sigma)\le\sum_{j=1}^n(n-j+h)p_j.
\]
Substituting $p_j=\sum_{k=1}^j\Delta_k$ and interchanging summations gives \eqref{eq:sum-SPT}.
\end{proof}

\begin{lemma}[Lower bounds on cumulative position coefficients]\label{lem:D-lower}
For every positive integer $q$,
\begin{align}
D_q&\ge B_1(q):=\frac{q^2}{2S}+\frac{q}{2s_m},\label{eq:B1}\\
D_q&\ge B_2(q):=\frac{(q+m/2)^2}{2S}-\frac18\sum_{i=1}^m\frac1{s_i}.\label{eq:B2}
\end{align}
\end{lemma}
\begin{proof}
Let $k_i$ be the number of the first $q$ position coefficients belonging to $M_i$. Then $\sum_i k_i=q$ and
\[
D_q=\sum_{i=1}^m\frac{k_i(k_i+1)}{2s_i}.
\]
The Cauchy--Schwarz inequality gives $\sum_i k_i^2/s_i\ge q^2/S$. Also, $\sum_i k_i/s_i\ge q/s_m$. Combining these inequalities establishes \eqref{eq:B1}. Completing the square and using Cauchy--Schwarz again yields
\begin{align*}
D_q&=\frac12\sum_{i=1}^m\frac{(k_i+1/2)^2}{s_i}-\frac18\sum_{i=1}^m\frac1{s_i}\\
&\ge\frac{(q+m/2)^2}{2S}-\frac18\sum_{i=1}^m\frac1{s_i},
\end{align*}
which is \eqref{eq:B2}.
\end{proof}

\begin{theorem}[Conditional exact PoA]\label{thm:conditional}
If $S>(2h-1)s_m$, then
\begin{equation}\label{eq:conditional}
\PoA_F(\svec,h)=\frac{S}{S_H}.
\end{equation}
\end{theorem}
\begin{proof}
In fact, the weak inequality $S\ge(2h-1)s_m$ suffices. By \eqref{eq:B1},
\[
D_q\ge\frac{q^2}{2S}+\frac{(2h-1)q}{2S}=\frac{q(q+2h-1)}{2S}.
\]
Using \eqref{eq:opt-increments} and $\Delta_j\ge0$, we have
\[
F(\sigma^*)\ge\frac1S\sum_{j=1}^n\Delta_j\frac{q_j(q_j+2h-1)}2.
\]
Combining this inequality with Lemma~\ref{lem:SPT-bound} yields $F(\sigma)\le (S/S_H)F(\sigma^*)$ for every equilibrium. Therefore, $\PoA_F\le S/S_H$. The lower bound in Theorem~\ref{thm:total-lower} establishes equality.
\end{proof}

\begin{corollary}\label{cor:h1}
If $h=1$, then $\PoA_F(\svec,1)=S/s_1$. In particular, for two uniform machines with speed ratio $v=s_2/s_1\ge1$, the exact total-completion-time PoA is $1+v$.
\end{corollary}
\begin{proof}
For $h=1$, the sufficient condition $S>s_m$ holds because there is at least one other positive machine speed. The claim follows from Theorem~\ref{thm:conditional}.
\end{proof}
This corollary contrasts with the two-machine makespan result: an increase in the relative speed of the LPT machine may have fundamentally different effects on the worst equilibrium efficiency under the two social objectives. Further, for distinct speeds, $S<ms_m$ implies that the sufficient condition in Theorem~\ref{thm:conditional} can hold only when $h\le m/2$. This implication does not establish the converse; the speed condition is sufficient rather than necessary.

\subsection{A general rank-weighted upper bound}\label{sec:dual}
The preceding exact characterization does not cover all speed vectors. We therefore use deviation inequalities for both groups of machines and optimize their weights. The resulting bound is not restricted by the number of jobs. The key is to combine a finite set of rank-dependent weights with an analytically controlled infinite tail.

\subsubsection{Weighting the equilibrium inequalities}
Index jobs in reverse global SPT priority order. For rank $r=1,\ldots,n$, let $q_r=p_{n-r+1}$ and $c_r=C_{n-r+1}(\sigma)$. Thus $q_1\ge\cdots\ge q_n>0$. Let $A_{ri}$ denote the total processing requirement preceding the job of rank $r$ if it were assigned to machine $M_i$. The equilibrium condition is $s_ic_r\le q_r+A_{ri}$. For each rank and machine, choose a nonnegative weight $z_{ri}$ satisfying
\begin{equation}\label{eq:z-normal}
\sum_{i=1}^m s_i z_{ri}=1,\qquad r=1,\ldots,n.
\end{equation}
Multiplying the equilibrium inequalities by their weights and summing gives
\begin{equation}\label{eq:weighted}
F(\sigma)\le\sum_{r=1}^n q_r\sum_{i=1}^m z_{ri}+\sum_{r=1}^n\sum_{i=1}^m z_{ri}A_{ri}.
\end{equation}
We reorganize the second term according to the jobs that contribute to preceding workloads. If the job of rank $r$ is assigned to an SPT machine $M_i$, its requirement contributes only to the deviation inequalities of ranks $j<r$. The corresponding weight sum is at most $\sum_{j<r}z_{ji}$. If the job is assigned to an LPT machine $M_i$, it can contribute to a different set of ranks. To account for ties without assuming distinct processing requirements, we use the conservative bound $\sum_{j\ne r}z_{ji}$.

Because each job is assigned to a single machine, its contribution is bounded by the maximum over machines, rather than the sum of the two group-specific bounds. Define
\begin{align}
t_r&=\max\left\{\max_{i\in H}\sum_{j<r}z_{ji},\;\max_{i\in L}\sum_{j\ne r}z_{ji}\right\},\label{eq:t-definition}\\
a_r&=\sum_{i=1}^m z_{ri}+t_r.\label{eq:a-definition}
\end{align}
Reordering the double sum in \eqref{eq:weighted} gives
\begin{equation}\label{eq:F-weighted}
F(\sigma)\le\sum_{r=1}^n a_rq_r.
\end{equation}
Let $A_k=\sum_{r=1}^k a_r$, where $k$ is the number of accumulated ranks, and set $q_{n+1}=0$. By summation by parts and Lemma~\ref{lem:slots},
\begin{equation}\label{eq:ratio-prefix}
\frac{F(\sigma)}{F(\sigma^*)}\le\frac{\sum_{k=1}^n(q_k-q_{k+1})A_k}{\sum_{k=1}^n(q_k-q_{k+1})D_k}
\le\max_{1\le k\le n}\frac{A_k}{D_k},
\end{equation}
where the second inequality follows from the nonnegativity of the differences $q_k-q_{k+1}$. Thus, if the weights can be chosen such that $A_k\le UD_k$ for every positive integer $k$, then $U$ is an upper bound on the PoA, independent of the number of jobs.

\subsubsection{A finite certificate for all job counts}
Choose an integer $N\ge1$ representing the number of ranks with free weights. Optimize the weights for the first $N$ ranks, and for every $r>N$ set
\begin{equation}\label{eq:z-tail}
z_{ri}=\begin{cases}
1/S_H,&i\in H,\\
0,&i\in L.
\end{cases}
\end{equation}
Define $B_i=\sum_{r=1}^N z_{ri}$ and let $T\ge\max_i B_i$. Because the LPT weights in the tail are zero, the LPT contribution in \eqref{eq:t-definition} for $r\le N$ needs only the first $N$ ranks. For $r>N$, the SPT contribution is at most $T+(r-N-1)/S_H$, and the LPT contribution is at most $T$. Hence
\begin{equation}\label{eq:a-tail}
a_r\le\frac{h}{S_H}+T+\frac{r-N-1}{S_H},\qquad r>N.
\end{equation}
For an instance with $n<N$, restrict the prescribed weights to its first $n$ ranks. Retaining the full $N$-rank sums in the upper bound on LPT contributions can only increase these coefficients and therefore remains valid. Thus a certificate based on the infinite prescribed sequence of weights covers instances both below and above $N$ jobs.

For any integer $y\ge0$, summing \eqref{eq:a-tail} gives the quadratic tail bound
\begin{equation}\label{eq:A-tail}
A_{N+y}\le A_N+\left(T+\frac{h-1/2}{S_H}\right)y+\frac{y^2}{2S_H}.
\end{equation}
Choose one of the two global quadratic lower bounds $B_1$ and $B_2$ on $D_k$ from Lemma~\ref{lem:D-lower}, denoting it by $B(k)$. In the implementation, we select the larger of $B_1(N)$ and $B_2(N)$ at the chosen cutoff, and use that same function throughout the tail. Both quadratics have leading coefficient $1/(2S)$, and $B(N)>0$. Their derivatives at $N$ are
\begin{equation*}
B_1'(N)=\frac{N}{S}+\frac1{2s_m},\qquad B_2'(N)=\frac{N+m/2}{S}.
\end{equation*}

\begin{lemma}[Finite upper-bound certificate]\label{lem:certificate}
Suppose the prescribed weights satisfy \eqref{eq:z-normal} and \eqref{eq:z-tail}, and the coefficients and $T$ are defined as above. If a number $U$ satisfies
\begin{equation}\label{eq:certificate}
\begin{aligned}
U&\ge S/S_H,\\
A_k&\le UD_k, &&k=1,\ldots,N,\\
A_N&\le UB(N),\\
T+(h-1/2)/S_H&\le UB'(N),
\end{aligned}
\end{equation}
then $\PoA_F(\svec,h)\le U$.
\end{lemma}
\begin{proof}
The required inequalities $A_k\le UD_k$ for $k\le N$ follow directly from \eqref{eq:certificate}. For $k=N+y$ with $y\ge0$, the quadratic form of $B$ gives
\[
UB(N+y)=UB(N)+UB'(N)y+\frac{U}{2S}y^2.
\]
By \eqref{eq:certificate}, each of the constant, linear, and quadratic coefficients on the right is at least the corresponding coefficient in \eqref{eq:A-tail}; in particular, $U/(2S)\ge1/(2S_H)$. Consequently,
\[
A_{N+y}\le UB(N+y)\le UD_{N+y}.
\]
All prefix inequalities therefore hold. By \eqref{eq:ratio-prefix}, every equilibrium ratio is at most $U$, which proves the result.
\end{proof}

\subsubsection{Linear programming formulation}
The finite certificate can be optimized via linear programming. Use nonnegative auxiliary variables $t_r$ and $T$ to dominate the maxima in \eqref{eq:t-definition} and the machine-wise weight sums, and define
\[
A_k=\sum_{r=1}^k\left(\sum_{i=1}^m z_{ri}+t_r\right),\qquad k=1,\ldots,N.
\]
\begin{theorem}[Rank-weighted linear programming upper bound]\label{thm:dual}
For every positive integer $N$, define $U_{\mathrm{dual}}(\svec,h,N)$ as the optimal value of the linear program
\begin{equation}\label{eq:dual-LP}
\begin{aligned}
\min\quad &U\\
\text{s.t.}\quad &\sum_{i=1}^m s_i z_{ri}=1, && r=1,\ldots,N,\\
&t_r\ge\sum_{j<r}z_{ji}, && r=1,\ldots,N,\ i\in H,\\
&t_r\ge\sum_{\substack{1\le j\le N\\j\ne r}}z_{ji}, &&r=1,\ldots,N,\ i\in L,\\
&T\ge\sum_{j=1}^N z_{ji}, &&i=1,\ldots,m,\\
&A_k\le UD_k, &&k=1,\ldots,N,\\
&A_N\le UB(N),\\
&T+(h-1/2)/S_H\le UB'(N),\\
&U\ge S/S_H,\quad z_{ri},t_r,T\ge0.
\end{aligned}
\end{equation}
Then for any positive nondecreasing speed vector and $1\le h<m$,
\begin{equation}\label{eq:sum-interval}
\frac{S}{S_H}\le\PoA_F(\svec,h)\le U_{\mathrm{dual}}(\svec,h,N).
\end{equation}
\end{theorem}
\begin{proof}
The lower bound follows from Theorem~\ref{thm:total-lower}. The first four groups of constraints in \eqref{eq:dual-LP} ensure the required normalization and upper bounds on contributions. The remaining constraints enforce the conditions in Lemma~\ref{lem:certificate}. Thus the objective value of every feasible solution is a valid upper bound on the PoA. The linear program is feasible: one may choose $z_{ri}=1/S_H$ for $i\in H$ and zero otherwise for every rank, set the auxiliary variables sufficiently large to dominate the required sums, and then take $U$ sufficiently large. Since the objective is bounded below and the program is feasible, its optimum is finite and is itself a valid upper bound.
\end{proof}

The model has $Nm+N+2$ decision variables after eliminating the expressions $A_k$. The cutoff $N$ is a computational parameter of the certificate and is not a restriction on the number of jobs. Each choice of $N$ provides a valid bound; one may take the minimum across several choices, although monotonicity with respect to $N$ is not assumed. If a rigorously certified upper bound equals $S/S_H$, the exact PoA follows. In finite-precision calculations, a small gap is interpreted only as numerical near-tightness unless equality can be independently certified.

\section{Computational experiments}\label{sec:experiments}
The purpose of the computational study is to quantify the width of the theoretical intervals \eqref{eq:makespan-interval} and \eqref{eq:sum-interval} for diverse speed configurations. Because the bounds depend on $(\svec,h)$ but not on the number or processing requirements of the jobs, sampling speed vectors directly is appropriate. In particular, these experiments do not estimate the PoA by enumerating equilibria for randomly generated job sets; the distinction is important when interpreting the reported gaps.

\subsection{Experimental design}
We adopt the machine counts, SPT machine counts, and speed ranges used in the uniform-machine experiments of \citet{zhang2025}. However, we use continuous rather than integer uniform distributions to ensure that all speeds can be distinct even when the number of machines exceeds the number of integers in a speed interval. For each configuration $(m,h,V)$, we independently generate 1,000 speed vectors by sampling $m$ speeds from the continuous uniform distribution on $[1,V]$ and sorting them in increasing order. This yields 36 configurations and 36,000 speed vectors, matching the total sample size of the uniform-machine experiments of \citet{zhang2025}. Unlike their job-level simulations, ours do not replicate a speed configuration by varying $n$, because such repetitions do not alter the theoretical bounds considered here. Table~\ref{tab:design} presents the experimental settings.

\begin{table}[!htbp]
\centering\caption{Experimental factors and parameter levels.}\label{tab:design}
\begin{tabularx}{\linewidth}{@{}lX@{}}\toprule
Factor & Levels or settings\\\midrule
Number of machines $m$ & $4,6,10,16$\\
Number of SPT machines $h$ & $1,2,3$ ($m=4$); $2,3,4$ ($m=6$); $3,5,8$ ($m=10$); $4,8,13$ ($m=16$)\\
Machine speeds & Continuous $\mathcal U(1,5)$, $\mathcal U(1,10)$, $\mathcal U(1,20)$\\
Speed ordering & $0<s_1<\cdots<s_m$\\
Replications per $(m,h,V)$ & 1,000\\
Total number of speed vectors & $36\times1{,}000=36{,}000$\\
Weight-optimization cutoff & Initially $N=8$; selected vectors refined with $N=32$\\
Numerical near-tightness tolerance & Absolute gap of at most $10^{-6}$\\
\bottomrule\end{tabularx}
\end{table}

\subsection{Implementation and reproducibility}
The computational analysis uses the archived random speed vectors, optimization results, and original Python implementation. We recomputed the reported statistics for the final bounds chosen in this paper from the original records, rather than rerunning all optimization problems. Speeds were generated by NumPy's \texttt{default\_rng}, with seed $20261204+10000m+100h+V$ for each parameter configuration. All stored speed vectors have strictly increasing positive speeds.

The makespan bounds $L_F$ and $U_T$ were evaluated using the piecewise-linear feasibility tests described in Section~\ref{sec:makespan}, with 38 bisection iterations. For $L_F$, the implementation retained the feasible-side endpoint with a small downward numerical allowance; for $U_T$, it used closed breakpoint relaxations, the upper endpoint of the search interval, and a small upward allowance. These precautions are intended to mitigate floating-point error, not to constitute rigorous interval-arithmetic certification.

For the total completion time, we solved the linear program \eqref{eq:dual-LP} for all 36,000 speed vectors with $N=8$, using SciPy's \texttt{linprog} interface to HiGHS. The 6,690 vectors whose initial absolute gap exceeded 0.001 were then refined using $N=32$. The reported numerical upper bound $\widehat U_{\mathrm{dual}}$ is the smaller of the two numerically reconstructed certificate bounds when both are computed and the $N=8$ bound otherwise.

To check the upper-bound conditions rather than merely rely on the solver's objective value, the nonnegative weights returned by the solver were normalized row by row to enforce \eqref{eq:z-normal} numerically. The quantities $t_r$, $T$, and $A_k$ were recomputed from these weights. With the selected $B$ from Lemma~\ref{lem:D-lower}, the reconstructed bound before the numerical safety allowance was
\begin{equation*}
\max\left\{\frac{S}{S_H},\ \max_{1\le k\le N}\frac{A_k}{D_k},\ \frac{A_N}{B(N)},\ \frac{T+(h-1/2)/S_H}{B'(N)}\right\}.
\end{equation*}
This expression satisfies the conditions of Lemma~\ref{lem:certificate} when evaluated in exact arithmetic. The implementation added $10^{-9}$ as a numerical allowance. The largest recorded initial row-normalization error was $4.44\times10^{-16}$. These are finite-precision checks, not formal exact-arithmetic certificates. A numerically vanishing gap is therefore not itself a proof of tightness.

The archived runs also computed an auxiliary lower bound and performed a separate sensitivity analysis with $N=80$ on 180 selected vectors. The auxiliary lower bound did not exceed $S/S_H$ in any of the 36,000 samples. It is consequently unnecessary for the results reported here. The $N=80$ sensitivity runs are not pooled into the primary sample. The makespan results throughout this paper use $L_F$ and $U_T$ only, rather than later mixed-integer strengthening procedures. The archived data and the original implementation are included in the supplementary material to support reproducibility.

\subsection{Performance measures}
For speed vector $a$, let $\underline P_a$ and $\overline P_a$ denote the lower bound and numerical upper bound for the social objective under consideration. Define the absolute gap and the percentage relative gap as
\begin{equation}\label{eq:gaps}
g_a=\overline P_a-\underline P_a,\qquad r_a=100\frac{g_a}{\underline P_a}.
\end{equation}
Let $B$ denote the number of speed vectors in a sample (here this notation is local to the computational section). We adopt the nine measures in Table~\ref{tab:metrics}: four summarize the magnitudes of the gaps and five measure the proportions of vectors meeting specified tolerances. In particular, the mean relative gap is the arithmetic mean of the individual relative gaps, rather than the ratio of the mean gap to the mean lower bound. The use of the lower bound as the denominator makes the relative gap comparable across speed vectors with different PoA scales. The indicator $\ind(\cdot)$ equals one if its argument is true and zero otherwise. We also report supplementary descriptive statistics on the bounds and gap distribution.

\begin{table}[!htbp]
\centering\caption{Nine evaluation measures for the theoretical intervals.}\label{tab:metrics}
\begin{tabularx}{\linewidth}{@{}rXl@{}}\toprule
No. & Measure & Formula\\\midrule
1 & Mean absolute gap & $\bar g=B^{-1}\sum_a g_a$\\
2 & Mean relative gap (\%) & $\bar r=B^{-1}\sum_a r_a$\\
3 & Maximum absolute gap & $g_{\max}=\max_a g_a$\\
4 & Maximum relative gap (\%) & $r_{\max}=\max_a r_a$\\
5 & Relative gap at most 1\% (\%) & $100B^{-1}\sum_a\ind(r_a\le1)$\\
6 & Relative gap at most 5\% (\%) & $100B^{-1}\sum_a\ind(r_a\le5)$\\
7 & Relative gap at most 10\% (\%) & $100B^{-1}\sum_a\ind(r_a\le10)$\\
8 & Relative gap at most 20\% (\%) & $100B^{-1}\sum_a\ind(r_a\le20)$\\
9 & Numerically near-tight (\%) & $100B^{-1}\sum_a\ind(g_a\le10^{-6})$\\
\bottomrule\end{tabularx}
\end{table}

\subsection{Overall results}
Table~\ref{tab:overall} reports the nine evaluation measures for all 36,000 speed vectors, and Table~\ref{tab:descriptive} provides supplementary descriptive statistics. For the makespan, the mean absolute gap is 0.147444 and the mean relative gap is 9.6724\%. Approximately 94.59\% of the speed vectors have a relative gap of at most 20\%, while 57.17\% have a gap of at most 10\%. Thus the bounds restrict the possible PoA to a relatively narrow interval in many cases. However, the largest relative gap is 46.7948\%, indicating that some speed configurations remain challenging.

\begin{figure}[!htbp]
\centering\includegraphics[width=.84\linewidth]{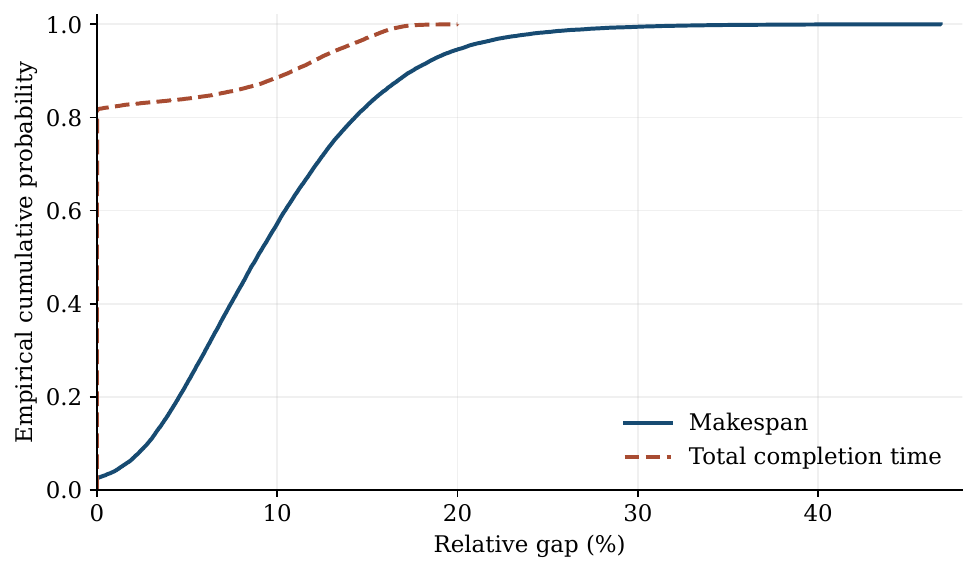}
\caption{Empirical cumulative distribution functions of the relative gaps over the 36,000 speed vectors.}\label{fig:cdf}
\end{figure}

For the total completion time, the mean absolute and relative gaps are 0.027929 and 1.9436\%, respectively. The relative gap is at most 1\% for 82.36\% of the vectors and at most 20\% for all vectors. The numerical near-tightness criterion is met by 29,402 vectors (81.67\%), compared with 922 vectors (2.56\%) for the makespan. Figure~\ref{fig:cdf} depicts the empirical cumulative distribution of the relative gaps. The total-completion-time distribution concentrates much more strongly near zero, although a small fraction of the speed vectors still yields appreciable gaps. These observations concern the widths of the theoretical intervals; they do not determine where the true PoA lies within each interval.

\begin{table}[htbp]
\centering
\caption{Nine evaluation measures across 36,000 speed vectors.}\label{tab:overall}
\begin{tabular}{@{}lrr@{}}
\toprule
Measure & Makespan & Total completion time\\
\midrule
Mean absolute gap & 0.147444 & 0.027929\\
Mean relative gap (\%) & 9.6724 & 1.9436\\
Maximum absolute gap & 0.548387 & 0.260190\\
Maximum relative gap (\%) & 46.7948 & 19.9900\\
Relative gap at most 1\% (\%) & 4.06 & 82.36\\
Relative gap at most 5\% (\%) & 22.89 & 84.04\\
Relative gap at most 10\% (\%) & 57.17 & 88.59\\
Relative gap at most 20\% (\%) & 94.59 & 100.00\\
Numerically near-tight (\%) & 2.56 & 81.67\\
\bottomrule
\end{tabular}
\end{table}
\begin{table}[htbp]
\centering
\caption{Supplementary descriptive statistics.}\label{tab:descriptive}
\begin{tabular}{@{}lrr@{}}
\toprule
Measure & Makespan & Total completion time\\
\midrule
Mean lower bound & 1.537475 & 4.389810\\
Mean upper bound & 1.684919 & 4.417739\\
Median absolute gap & 0.133978 & 0.000000\\
90th percentile of absolute gap & 0.275960 & 0.157986\\
95th percentile of absolute gap & 0.316140 & 0.194710\\
Numerically near-tight count & 922 & 29,402\\
\bottomrule
\end{tabular}
\end{table}

\subsection{Effects of the number of machines and the SPT group size}
Table~\ref{tab:machine} groups the results by the number of machines. The mean absolute makespan gap increases from 0.094990 for $m=4$ to 0.213044 for $m=16$, and the corresponding mean relative gap increases from 6.5731\% to 13.6486\%. This may reflect the increasing scope for discrete packing restrictions and more complex equilibrium structures, neither of which is fully represented by the threshold-capacity relaxation or the fluid construction. It is an empirical trend across the sampled configurations, not a monotonicity result for arbitrary speed vectors.

\begin{figure}[!htbp]
\centering\includegraphics[width=.95\linewidth]{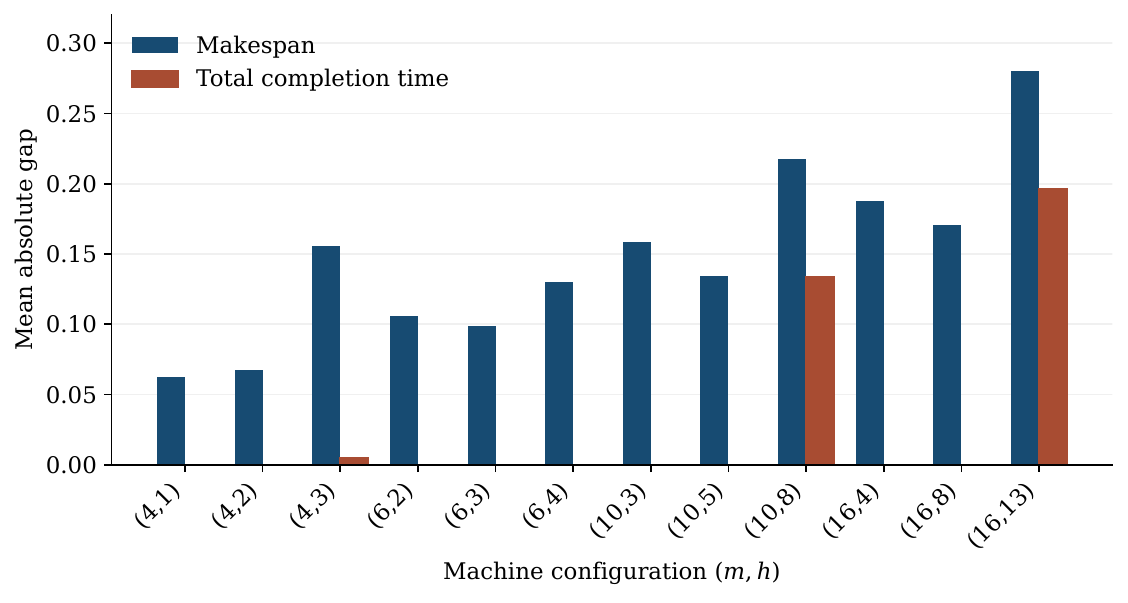}
\caption{Mean absolute gaps for the two objectives across the 12 machine configurations. Each group contains 3,000 speed vectors.}\label{fig:groups}
\end{figure}

The total-completion-time results exhibit a different pattern. In particular, all samples with $m=6$ are numerically near-tight. For $m=10$ and $m=16$, the aggregate near-tightness proportions are approximately two thirds. The joint effects of $m$ and $h$ are examined in Table~\ref{tab:groups} and Fig.~\ref{fig:groups}.

\begin{table}[htbp]
\centering
\caption{Mean gaps and near-tightness by number of machines.}\label{tab:machine}
\small
\begin{tabular}{@{}crrrrr@{}}
\toprule
$m$ & \multicolumn{2}{c}{Makespan} & \multicolumn{3}{c}{Total completion time}\\
\cmidrule(lr){2-3}\cmidrule(l){4-6}
 & Abs. gap & Rel. (\%) & Abs. gap & Rel. (\%) & Near-tight (\%)\\
\midrule
4 & 0.094990 & 6.5731 & 0.001675 & 0.1193 & 93.34\\
6 & 0.111762 & 7.4749 & 0.000000 & 0.0000 & 100.00\\
10 & 0.169980 & 10.9930 & 0.044535 & 3.0741 & 66.68\\
16 & 0.213044 & 13.6486 & 0.065506 & 4.5812 & 66.67\\
\bottomrule
\end{tabular}
\end{table}
\begin{table}[htbp]
\centering
\caption{Mean gaps and near-tightness by machine configuration.}\label{tab:groups}
\small
\begin{tabular}{@{}ccrrrrr@{}}
\toprule
$m$ & $h$ & \multicolumn{2}{c}{Makespan} & \multicolumn{3}{c}{Total completion time}\\
\cmidrule(lr){3-4}\cmidrule(l){5-7}
 &  & Abs. gap & Rel. (\%) & Abs. gap & Rel. (\%) & Near-tight (\%)\\
\midrule
4 & 1 & 0.062304 & 5.1885 & 0.000000 & 0.0000 & 100.00\\
4 & 2 & 0.067246 & 4.5702 & 0.000000 & 0.0000 & 100.00\\
4 & 3 & 0.155419 & 9.9606 & 0.005025 & 0.3578 & 80.03\\
6 & 2 & 0.106167 & 7.9145 & 0.000000 & 0.0000 & 100.00\\
6 & 3 & 0.098920 & 6.5271 & 0.000000 & 0.0000 & 100.00\\
6 & 4 & 0.130198 & 7.9830 & 0.000000 & 0.0000 & 100.00\\
10 & 3 & 0.158216 & 11.8352 & 0.000000 & 0.0000 & 100.00\\
10 & 5 & 0.134042 & 8.7924 & 0.000000 & 0.0000 & 100.00\\
10 & 8 & 0.217681 & 12.3514 & 0.133604 & 9.2224 & 0.03\\
16 & 4 & 0.187987 & 14.3925 & 0.000000 & 0.0000 & 100.00\\
16 & 8 & 0.170774 & 11.0803 & 0.000000 & 0.0000 & 100.00\\
16 & 13 & 0.280371 & 15.4730 & 0.196518 & 13.7435 & 0.00\\
\bottomrule
\end{tabular}
\end{table}

The largest mean absolute total-completion-time gaps occur for $(m,h)=(10,8)$ and $(16,13)$, with values of 0.133604 and 0.196518, respectively. Both groups contain a high proportion of SPT machines. The conservative estimate of LPT contributions and the finite-tail certificate may contribute to the remaining gap. In contrast, all 27,000 vectors belonging to the nine configurations other than $(4,3)$, $(10,8)$, and $(16,13)$ satisfy the numerical near-tightness criterion. The configurations with $h=m/2$ are particularly well covered in this sample. However, the observations do not establish a general exact-PoA theorem solely from the number of SPT machines.

\subsection{Effect of the speed sampling range}
Table~\ref{tab:range} reports the mean gaps for each continuous uniform speed range. As the upper endpoint of the sampling interval increases from 5 to 20, the mean relative makespan gap increases from 8.8799\% to 10.3281\%, whereas the mean relative total-completion-time gap decreases from 2.2739\% to 1.6718\%. The opposing tendencies may reflect the different mechanisms captured by the two upper bounds: the makespan bound depends on the preceding workloads of a critical job and threshold capacities, whereas the total-completion-time bound combines speed-normalized deviation inequalities and optimal position coefficients. Changing a sampling range does not amount to varying the speed ratio of a single fixed configuration, so the observed patterns should not be interpreted as deterministic comparative statics.

\begin{table}[htbp]
\centering
\caption{Mean gaps by speed sampling range.}\label{tab:range}
\small
\begin{tabular}{@{}crrrr@{}}
\toprule
Speed range & \multicolumn{2}{c}{Makespan} & \multicolumn{2}{c}{Total completion time}\\
\cmidrule(lr){2-3}\cmidrule(l){4-5}
 & Abs. gap & Rel. (\%) & Abs. gap & Rel. (\%)\\
\midrule
$\mathcal U(1,5)$ & 0.141498 & 8.8799 & 0.031997 & 2.2739\\
$\mathcal U(1,10)$ & 0.148892 & 9.8091 & 0.027280 & 1.8852\\
$\mathcal U(1,20)$ & 0.151941 & 10.3281 & 0.024510 & 1.6718\\
\bottomrule
\end{tabular}
\end{table}

\subsection{Effect of the rank cutoff and coverage of the exact-PoA condition}
Table~\ref{tab:refine} compares the initial $N=8$ bound and the final bound after the selected $N=32$ refinements. The mean absolute gap decreases from 0.054567 to 0.027929, a reduction of 48.82\%, and the maximum relative gap decreases from 61.9055\% to 19.9900\%. Thus the cutoff has a tangible effect on the upper-bound quality for some speed vectors. Refinement and retention of the best existing certificate improve the computed interval, although the results do not imply that increasing the cutoff will always close the gap.

The exact characterization in Theorem~\ref{thm:conditional} can also be assessed in terms of its coverage of the sampled speed vectors. Table~\ref{tab:condition} reports the cross-classification of the sufficient condition $S>(2h-1)s_m$ and numerical near-tightness. The condition is satisfied by 12,261 vectors (34.06\% of the full sample); no equality case is present in the data. The PoA for each of these vectors is analytically determined by Theorem~\ref{thm:conditional}. Among the remaining 23,739 vectors, 17,141 (72.21\%) also satisfy the numerical near-tightness criterion. Thus the empirical effectiveness of the rank-weighted upper bound extends well beyond the speed vectors covered by the sufficient condition. Unless supported by a separate exact certificate, however, this numerical coincidence should not be equated with analytical tightness.

\begin{table}[htbp]
\centering
\caption{Effect of the weight-optimization cutoff for the total completion time.}\label{tab:refine}
\begin{tabular}{@{}lrr@{}}
\toprule
Measure & Initial $N=8$ & Best of $N=8,32$\\
\midrule
Mean upper bound & 4.444377 & 4.417739\\
Mean absolute gap & 0.054567 & 0.027929\\
Mean relative gap (\%) & 3.7728 & 1.9436\\
Maximum absolute gap & 0.954974 & 0.260190\\
Maximum relative gap (\%) & 61.9055 & 19.9900\\
Numerically near-tight count & 29,293 & 29,402\\
\bottomrule
\end{tabular}
\end{table}
\begin{table}[htbp]
\centering
\caption{Coverage of the sufficient speed condition and numerical near-tightness.}\label{tab:condition}
\begin{tabular}{@{}lrrr@{}}
\toprule
Speed condition & Near-tight & Not near-tight & Total\\
\midrule
$S>(2h-1)s_m$ & 12,261 & 0 & 12,261\\
Condition not satisfied & 17,141 & 6,598 & 23,739\\
Total & 29,402 & 6,598 & 36,000\\
\bottomrule
\end{tabular}
\end{table}

\subsection{Discussion and limitations}
Taken together, the computational results indicate that the two pairs of bounds provide useful information about worst equilibrium efficiency without requiring the enumeration of job instances. The makespan bounds give a mean relative gap below 10\% in the sampled population, while the total-completion-time bounds give a mean relative gap below 2\%. The remaining gaps identify directions for improving the theoretical relaxations, particularly for larger machine configurations and for systems with many SPT machines.

The experiment is limited to four machine counts and three continuous uniform speed ranges. It may underrepresent highly skewed speed vectors or other extreme configurations. The reported gap proportions therefore cannot be used to establish an exact bound outside the stated analytical conditions. Furthermore, the sample concerns speed-dependent theoretical bounds, not observed inefficiency ratios for individual realized production schedules. Finally, the calculations rely on floating-point arithmetic. The theoretical results hold in exact arithmetic, but near-tightness in the reported numerical results must be distinguished from a mathematical proof of equality.

\section{Conclusions and future research}\label{sec:conclusion}
This paper investigated the worst equilibrium efficiency of scheduling games under mixed SPT--LPT coordination mechanisms on identical and uniform machines. For identical machines, we established that the exact PoA for the total completion time is $m/h$, closing the gap between the earlier lower bound and the upper bound for arbitrary SPT group sizes. For two uniform machines, we characterized the makespan PoA as a piecewise function of the speed ratio and proved that its maximum is $\sqrt{2}$.

For general uniform machines with distinct speeds, we derived the speed-dependent makespan interval $L_F\le\PoA_{\Cmax}\le U_T$ using an equilibrium construction and a threshold-capacity relaxation. For the total completion time, we established $S/S_H\le\PoA_F\le U_{\mathrm{dual}}$ and proved that the exact PoA equals $S/S_H$ when $S>(2h-1)s_m$. In contrast to earlier bounds depending on the number of jobs or the ratio of extreme speeds, these results incorporate the partition of machines into the two policy groups and retain the entire speed vector. They can therefore be used to assess the potential equilibrium inefficiency of a specified equipment configuration independently of the number of jobs.

Computational experiments on 36,000 strictly heterogeneous speed vectors yielded mean relative gaps of 9.6724\% and 1.9436\% for the makespan and total completion time, respectively. Approximately 81.67\% of the total-completion-time intervals were numerically near-tight. These results reveal substantial differences between the analytical tractability of the two objectives and help identify speed configurations for which further theoretical improvements would be most valuable.

Several research directions remain. For the makespan, one may incorporate more detailed packing restrictions on critical and blocking jobs and develop richer lower-bound constructions. For the total completion time, exploiting the exact LPT priority contributions rather than their conservative rank-independent estimates may further strengthen the upper bound. Another direction is to relax the assumption that every SPT machine is no faster than every LPT machine while holding the policy assignment fixed. This would require revisiting equilibrium existence as well as efficiency. Extensions to dynamic arrivals and batch-processing environments would also broaden the applicability of the mixed coordination framework to decentralized manufacturing.

\section*{Acknowledgements}
This work was supported by Shandong Provincial Natural Science Foundation under Grant ZR2025MS89,
and the Humanities and Social Sciences Research Project of the Ministry of Education of China under Grant 25YJC630185,
and the National Natural Science Foundation of China under Grant 12671373.

\section*{Data and code availability}
The archived 36,000 speed vectors and optimization results, the original Python implementation, and the scripts used to regenerate the reported tables and figures are provided in the accompanying reproducibility package. The reported statistics were recalculated from these archived results.


\end{document}